\documentclass[11pt,a4paper]{article}
\usepackage[utf8]{inputenc}
\usepackage[T1]{fontenc}
\usepackage{lmodern}
\usepackage[margin=25mm]{geometry}
\usepackage{amsmath,amssymb,booktabs,array,tabularx}
\usepackage{graphicx,longtable,xcolor,microtype,enumitem,float}
\usepackage[hidelinks]{hyperref}
\usepackage{xurl}
\hypersetup{pdftitle={Intelligent Index for Social and Economic Discontent},pdfauthor={Muhammad Aldy Hassan, Hokky Situngkir}}
\setlist{nosep,leftmargin=*}
\setlist[itemize]{label=$\circ$}
\newcolumntype{P}[1]{>{\raggedright\arraybackslash}p{#1}}
\newcolumntype{Y}{>{\raggedright\arraybackslash}X}

\newcommand{\doilink}[1]{\href{https://doi.org/#1}{doi:\nolinkurl{#1}}}

\makeatletter
\let\paperMakeCaption\@makecaption
\long\def\@makecaption#1#2{\begingroup\small\paperMakeCaption{#1}{#2}\endgroup}
\makeatother

\begin{document}\pagecolor{white}\color{black}\frenchspacing
\leftskip=0pt\rightskip=0pt\parfillskip=0pt plus 1fil\relax

\begin{center}
{\LARGE\bfseries Intelligent Index for Social and Economic Discontent\par}
\vspace{10mm}
{\large Muhammad Aldy Hassan}\\
{\small Dept. Computational Sociology, Bandung Fe Institute}\\[3mm]
{\large Hokky Situngkir}\\
{\small Dept. Computational Sociology, Bandung Fe Institute}
\end{center}
\vspace{10mm}

\begin{abstract}
\noindent Aggregate economic indicators can improve while social pressure builds unnoticed. This paper develops Grievance, a weekly province-level index of socioeconomic pressure in Indonesia, built on a view of discontent as dissatisfaction that can persist without surfacing as collective action. Indicators observed at very different frequencies are placed on a common province-week calendar, with a joint state-space model and extended Kalman filter estimating slow-moving indicators between official releases. The main analytical novelty lies in aggregation: instead of fixed weights, a large language model reads each region's history and statistical evidence on dependencies among indicators, then writes and selects an executable aggregation program for each province and week, which a separate executor fits, runs, and checks. The index is evaluated in a backtest that respects information timing: signals are scores exceeding a rolling threshold from prior weeks, matched one-to-one with later protest onsets. National and Jakarta signals precede half of the evaluated protests, yet most signals are followed by no recorded event, so the index serves better as a diagnostic of local conditions than as a predictor of unrest.

\end{abstract}
\vspace{10mm}

\section{Introduction}\label{introduction}

Assessments of the economy often begin with growth, inflation, the rupiah exchange rate, and the Indonesia Composite Index (IHSG). Economic growth shows how much Indonesia's production of goods and services has changed from the previous year after accounting for price changes\nobreak\hspace{0.25em}\cite{short1}. In financial markets, the IHSG summarises movements in the prices of shares listed on the exchange\nobreak\hspace{0.25em}\cite{short2}. Exchange-rate movements can also reach households, including through the prices of imported goods\nobreak\hspace{0.25em}\cite{short3}. When several indicators improve, it is reasonable to expect everyday living conditions to improve as well.

At the household level, changes in economic conditions are reflected, in part, in purchasing power. When food prices rise faster than incomes, households must allocate a larger share of their earnings to maintain the same level of food consumption. Their ability to meet basic needs also depends on the certainty of earning an income, especially when they rely on daily work. These differences in pressure across households are not immediately visible in national growth figures. When some economic indicators improve while people voice their concerns through protests, what data can help trace the pressures they face?

This question is particularly relevant to the people's protests in Jakarta throughout 2025. On 20 May, \href{https://katadata.co.id/berita/industri/682c37f518911/lebih-dari-1000-ojol-demo-di-kawasan-patung-kuda-jalan-merdeka-selatan-ditutup}{Katadata} reported that more than a thousand drivers gathered near the Patung Kuda monument to protest deductions from their earnings by platform operators. By late August, the issues bringing people onto the streets had changed. \href{https://www.investing.com/news/world-news/indonesian-police-clash-with-protesters-against-parliamentarians-salaries-4209114}{Reuters} reported protests against legislators' pay and benefits near the House of Representatives (DPR) on 25 August. In its \href{https://www.investing.com/news/world-news/police-killing-sparks-indonesia-unrest-in-first-major-test-for-prabowo-presidency-4216835}{subsequent coverage}, Reuters described how the protests spread after the death of ride-hailing driver Affan Kurniawan on 28 August. The unrest affected facilities that residents use every day. On 30 August, the Jakarta provincial government reported that seven Transjakarta bus stops had been set on fire\nobreak\hspace{0.25em}\cite{short4}.

What was known about the economy when these demonstrations took place? In a release dated 5 August, Bank Indonesia reported that Indonesia's economy grew by 5.12 per cent year on year in the second quarter, up from 4.87 per cent in the first quarter\nobreak\hspace{0.25em}\cite{short5}. Statistics Indonesia (BPS) had also announced that the poverty rate fell from 8.57 per cent in September 2024 to 8.47 per cent in March 2025\nobreak\hspace{0.25em}\cite{short6}. Both measures describe periods before the social protests. On the stock exchange, Katadata's market-closing reports recorded an IHSG \href{https://katadata.co.id/finansial/bursa/68b028240e0cc/ihsg-sempat-tembus-rekor-8022-ada-transaksi-crossing-di-bbca-dssa-rise-rmke}{increase of 0.20 per cent on 28 August} and a \href{https://katadata.co.id/finansial/bursa/68b1794f87ef8/ihsg-rontok-1-53-di-tengah-demo-ada-transaksi-crossing-saham-di-aadi-dan-bbca}{decline of 1.53 per cent on 29 August}. Thus, while people were voicing their concerns, some publicly available indicators did show improvement. Understanding why drivers questioned their earnings or why families were beginning to struggle with bills requires looking more closely at the sources of those pressures.

For low-income households and vulnerable middle-income groups, these pressures involve two related questions. How much must they pay for everyday necessities, and how certain is the income available to cover those expenses? Food prices help describe the first, while employment data shed light on the second. When families begin to struggle with payment obligations, some of that financial pressure may also become visible in lending data. These three sources describe conditions across a region as a whole. The experiences of particular income groups still require observation at the household level.

Some of the problems people face also leave traces beyond economic records. Crime and political news reflect concerns about security, demands, and disputes that attract public attention. Police reports offer another perspective through cases reported to the authorities. An event may receive extensive coverage yet generate only one police report. Reading changes in these two sources together helps assess why attention to a particular issue appears to be increasing.

Situngkir describes a person's dissatisfaction with their living conditions as \emph{grievance}. In his model, perceived hardship and assessments of state legitimacy help shape that dissatisfaction. Group ties and the influence of others then matter when a person decides whether to join collective action\nobreak\hspace{0.25em}\cite{short7}. This distinction between dissatisfaction and participation provides the conceptual foundation for the present study. The focus is on pressures that may persist even when they have not emerged as social and even mass protest. To approach these pressures, the five sources described above are used to trace economic and social conditions within a region. The adaptation concerns this understanding of discontent, while the index calculation is developed from relationships among regional data. Personal experiences and citizens' assessments of state legitimacy still require separate observation.

This leads to the need to read the five sources together. The study develops Grievance, an index that tracks changes in the pressures facing communities in each region from week to week. Relationships among variables may also differ across places and over time. Given the many patterns that must be examined for each province and week, GPT-6 Astra is used to develop and select aggregation programs from the data and statistical evidence provided. The weekly scores are then compared with the onset dates of demonstrations that attracted widespread attention. Were increases in the index already visible before the protest began? When the national index, the DKI Jakarta index, and the indices for the other 33 provinces are compared, do their signals precede the same demonstrations or different ones?

\section{Five Sources on a Common Calendar}\label{five-sources-on-a-common-calendar}

Food-price series can be read day by day. For rice, for example, a record gives the price in rupiah per kilogram in a particular region on a particular date. PIHPS records traditional-market prices every working day\nobreak\hspace{0.25em}\cite{short8}. For news and police reports, a new record appears whenever an article is published or a report is filed. An article has a title, publisher, and publication date. A police report has a report identifier, region, and reporting date\nobreak\hspace{0.25em}\cite{short9}. A region may have several articles or reports on the same day.

Data on the open unemployment rate (\emph{tingkat pengangguran terbuka}, TPT) become available whenever BPS completes a survey round\nobreak\hspace{0.25em}\cite{short10,short11}. The Financial Services Authority (OJK) reports outstanding financing balances at the end of each month\nobreak\hspace{0.25em}\cite{short12}. These balances can be used to calculate TWP90, the percentage of outstanding financing more than 90 days overdue\nobreak\hspace{0.25em}\cite{short13}. Between official observations, TPT and TWP90 need to be estimated so that both can be read on the same weekly calendar.

\begin{table}[H]\centering\small
\caption{Data Forms and Observation Frequencies across the Five Sources}
\begin{tabularx}{\linewidth}{@{}P{24mm}P{51mm}Y@{}}
\toprule
Block & Observation frequency & Original data form\\
\midrule
Food prices & Daily, on working days\nobreak\hspace{0.25em}\cite{short8}. & Traditional-market prices from PIHPS in rupiah per commodity unit, by region and date. \\[3pt]
News & Per article, by publication date. & Online articles on crime or politics, with titles, publishers, and dates. Google News RSS supplements coverage when needed. \\[3pt]
Police reports & Per report, by reporting date\nobreak\hspace{0.25em}\cite{short9}. & Pusiknas records from the Indonesian National Police Criminal Investigation Agency, with report identifiers and regions. \\[3pt]
Unemployment & Per Sakernas survey round. The TPT history uses February and August rounds. The quarterly series also covers May and November. & The percentage of the labour force that is unemployed, by province (BPS Tables 543 and 2562)\nobreak\hspace{0.25em}\cite{short10,short11}. Population aged 15 and over by province and activity, in persons (BPS Table 1907)\nobreak\hspace{0.25em}\cite{short14}. \\[3pt]
Financing & Monthly\nobreak\hspace{0.25em}\cite{short12}. & Outstanding financing balances at month-end, in rupiah by province, broken down by segment and repayment quality\nobreak\hspace{0.25em}\cite{short15,short12}. \\[3pt]
\bottomrule\end{tabularx}\end{table}

To read the five sources together, Grievance uses one province and one week as its unit of comparison. Each week runs from Monday to Sunday and is labelled with its final date. A value labelled 1 November 2026, for example, refers to 26 October through 1 November. Prices, articles, and police reports can be summarised from dated records within that interval. For TPT and TWP90, the latest available official observations must first be identified, along with a way to estimate conditions between observations. The date on the index identifies the week being measured. The release dates of the sources and the publication time of the index are considered separately in the evaluation.

\subsection*{From Daily Records to Weekly Changes}\label{from-daily-records-to-weekly-changes}

For prices, the aim is to track the magnitude of movement. A change of one thousand rupiah means something different to buyers depending on whether an item is inexpensive or costly. In price analysis, Cont expresses relative changes as the difference between the logarithms of two prices\nobreak\hspace{0.25em}\cite{short16}. Grievance uses the same form for food prices and takes its absolute value so that increases and decreases of equal magnitude receive equal weight. To represent a week, the study uses the median of the daily log prices for each commodity. Each of two consecutive weeks must contain at least three days with positive prices and consistent units. The ten commodities tracked are rice, chicken, beef, eggs, shallots, garlic, red chillies, bird's eye chillies, cooking oil, and sugar\nobreak\hspace{0.25em}\cite{short8}.

To follow the calculation, consider one region and one commodity. The letter \(t\) denotes the week being observed. The median log price in that week is written as \(\ell_t\), and the median for the previous week as \(\ell_{t-1}\). The absolute difference between them is then multiplied by 100. The resulting price input, \(x_t\), is calculated as follows.

\[x_t=100\,|\ell_t-\ell_{t-1}|\]

News and police reports enter the index as counts of articles and reports for each province in each week. Articles are classified by the region covered, publication date, and topic. After duplicate copies of the same article are removed, two weekly counts remain: crime articles and political articles. Articles covering both topics are counted once in the crime group. The same source is used for the week being assessed and its reference period. Two outlets covering the same event can contribute two articles, so this count represents the intensity of news coverage. For police data, Pusiknas reports are grouped by province and reporting week\nobreak\hspace{0.25em}\cite{short9}. Each report number is counted once, including when its record reappears in a data update. The result is the number of police reports recorded in that province during the week.

\subsection*{Regions Included in the Comparison}\label{regions-included-in-the-comparison}

The number of regions in the index follows the data that can be compared from week to week. The PIHPS food-price series used in this study still follows the 34-province division that preceded the creation of new provinces in Papua\nobreak\hspace{0.25em}\cite{short17}. In that series, Papua and West Papua each have a single price history. If the index were presented directly for 38 provinces, Central Papua and South Papua, for example, would receive the same prices from the former Papua series, even though prices in the two areas may move differently.

The index is therefore calculated for 32 provinces and two regions using their former boundaries, Papua and West Papua. To keep the comparison consistent, unemployment and financing data for the newly created provinces are also combined according to those boundaries. For TWP90, each province's weight follows its outstanding financing balance, because the overdue percentage is calculated relative to that balance\nobreak\hspace{0.25em}\cite{short13}. For unemployment, the appropriate weights follow from the way TPT is calculated.

\subsection*{Calculating the Open Unemployment Rate}\label{calculating-the-open-unemployment-rate}

BPS measures unemployment through the National Labour Force Survey (Sakernas). Each survey round shows the percentage of the labour force that is unemployed in a province in the reference month. From the BPS table on the open unemployment rate by province (Table 543), this study uses the February and August results\nobreak\hspace{0.25em}\cite{short10}. BPS also publishes a quarterly series for the same indicator (Table 2562), with observations in February, May, August, and November\nobreak\hspace{0.25em}\cite{short11}. Between these survey rounds, there is no new official TPT figure each week.

To understand how the percentage is calculated, consider the underlying numbers of people. The BPS table on the population aged 15 and over by province and activity during the preceding week (Table 1907) records, among other quantities, the number employed, the number unemployed, and the size of the labour force in the survey rounds it covers\nobreak\hspace{0.25em}\cite{short14}. For a province \(i\) in one survey round, let \(B_i\) denote the number employed and \(U_i\) the number unemployed. Their sum is the labour force, \(A_i\). The unemployed share of that labour force, expressed as a percentage, is the province's open unemployment rate, \(r_i\)\nobreak\hspace{0.25em}\cite{short18}.

\[A_i=B_i+U_i,\qquad r_i=100\,\frac{U_i}{A_i}.\]

For example, consider August survey results from two hypothetical provinces that will be combined into one analytical region. In province A, 9,500 people are employed and 500 are unemployed. Its labour force is 10,000, giving a TPT of 5\%. In province B, 1,800 are employed and 200 are unemployed. Its labour force is 2,000 and its TPT is 10\%. If the survey covers both provinces in the same period, there are 700 unemployed people in a combined labour force of 12,000. The regional TPT is approximately 5.83\%. Giving the two percentages equal weight would produce 7.5\%, even though province A's labour force is five times larger.

The same principle applies when aligning regional boundaries. If \(G\) is the set of provinces making up a historical region, its combined TPT, \(r_G\), is the average provincial TPT weighted by labour-force size. For data from a single survey round, this is equivalent to dividing the combined number unemployed by the combined labour force.

\[r_G=\frac{\sum_{i\in G} A_i r_i}{\sum_{i\in G} A_i}=100\,\frac{\sum_{i\in G} U_i}{\sum_{i\in G} A_i}.\]

In Grievance processing, TPT values for survey months come from the BPS percentage tables. Labour-force counts from the population-by-activity table (Table 1907) provide the weights when several provinces are combined\nobreak\hspace{0.25em}\cite{short14}. To combine weekly estimates between surveys, the model uses each province's estimated TPT and weights from an earlier available labour-force period. If an older survey reports only the parent province, that observation is used once for the parent province's coverage.

To avoid counting a survey round twice, TPT figures are matched by province and reference month. If the August figure for the same province appears in both TPT tables, one observation from the quarterly series is used after checking its geographical coverage. The February and August series fills periods not already covered. In the reconstruction, observations are placed at the end of their reference month. This date is retained alongside the weekly estimates so that readers can see how far each estimate lies from the latest observation.

\subsection*{From Monthly Financing Balances to TWP90}\label{from-monthly-financing-balances-to-twp90}

In its monthly statistics on technology-based peer-to-peer lending services (LPBBTI), OJK records the financing still outstanding at the end of the month. For each province, the tables distinguish conventional and sharia financing. Within each segment, balances in rupiah are broken down by repayment quality, from performing to non-performing\nobreak\hspace{0.25em}\cite{short12}. These figures allow a question central to payment pressure to be addressed: of all the money still outstanding in the province, what share is more than 90 days past its due date?

To calculate this, consider one province and one reporting month. Summing the balances across all categories in both segments gives total outstanding financing, denoted by \(S\). Summing only the non-performing category in the two segments gives the portion more than 90 days overdue, denoted by \(M\). The balance \(M\) is already included in \(S\). Provided that the total balance is positive, dividing the two gives a proportion, which is multiplied by 100 to express TWP90 as a percentage\nobreak\hspace{0.25em}\cite{short13}.

\[\mathrm{TWP90}=100\,\frac{M}{S}.\]

As an illustration, suppose that at month-end a province has Rp80 billion in conventional financing, of which Rp2 billion is more than 90 days overdue. In the sharia segment, Rp2 billion of a Rp20 billion balance is also more than 90 days overdue. Across both segments, overdue balances total Rp4 billion out of Rp100 billion outstanding. TWP90 for that month is 4\%. In other words, for every Rp100 still outstanding, Rp4 is more than 90 days overdue. The report provides one observation for the end of that month. A weekly estimate is still needed to determine the value entering the index on a Sunday before the next report.

\subsection*{Weekly Estimation between Official Observations}\label{weekly-estimation-between-official-observations}

On a Sunday in March, for example, prices, news, and police reports for that week can already be summarised. However, the latest official TWP90 figure may still describe the financing position at the end of February, and the next quarterly TPT survey after February takes place in May. To supply these two inputs for the week being assessed, Grievance starts from the latest observations and the economic information available up to that week.

TPT and TWP90 are estimated jointly in a state-space model using an extended Kalman filter\nobreak\hspace{0.25em}\cite{short19}. For each province, the filter carries the previous week's estimate forward to the week being calculated, accounting for patterns across regions, local conditions, and changes in the economic context. When a new official figure becomes available, the filter updates the estimate using that observation. Principal component analysis (PCA) summarises variation shared by several contextual variables, following Hotelling's approach\nobreak\hspace{0.25em}\cite{short20,short21}. When the model estimates the effects of the context on the two indicators, ridge regression penalises large coefficients, following Hoerl and Kennard\nobreak\hspace{0.25em}\cite{short22,short23}.

The filter calculates changes from week to week on the logit scale, a term introduced by Berkson in 1944\nobreak\hspace{0.25em}\cite{short24}. The logit changes how a percentage is represented so that an estimate can rise or fall while remaining between 0\% and 100\% when transformed back to a percentage\nobreak\hspace{0.25em}\cite{short25}. A TPT of 10\%, for example, means that 10 out of every 100 people in the labour force are unemployed. If the unemployed proportion is written as \(p\), then \(1-p\) is the remaining proportion. The logit takes the natural logarithm of their ratio, \(\ln[p/(1-p)]\). For \(p=0.10\), the ratio is 10 to 90 and the logit is approximately \(-2.20\). Figure 1 shows when the estimate is updated and transformed back to a percentage.

\begin{figure}[H]
\centering
\includegraphics[width=106mm,keepaspectratio]{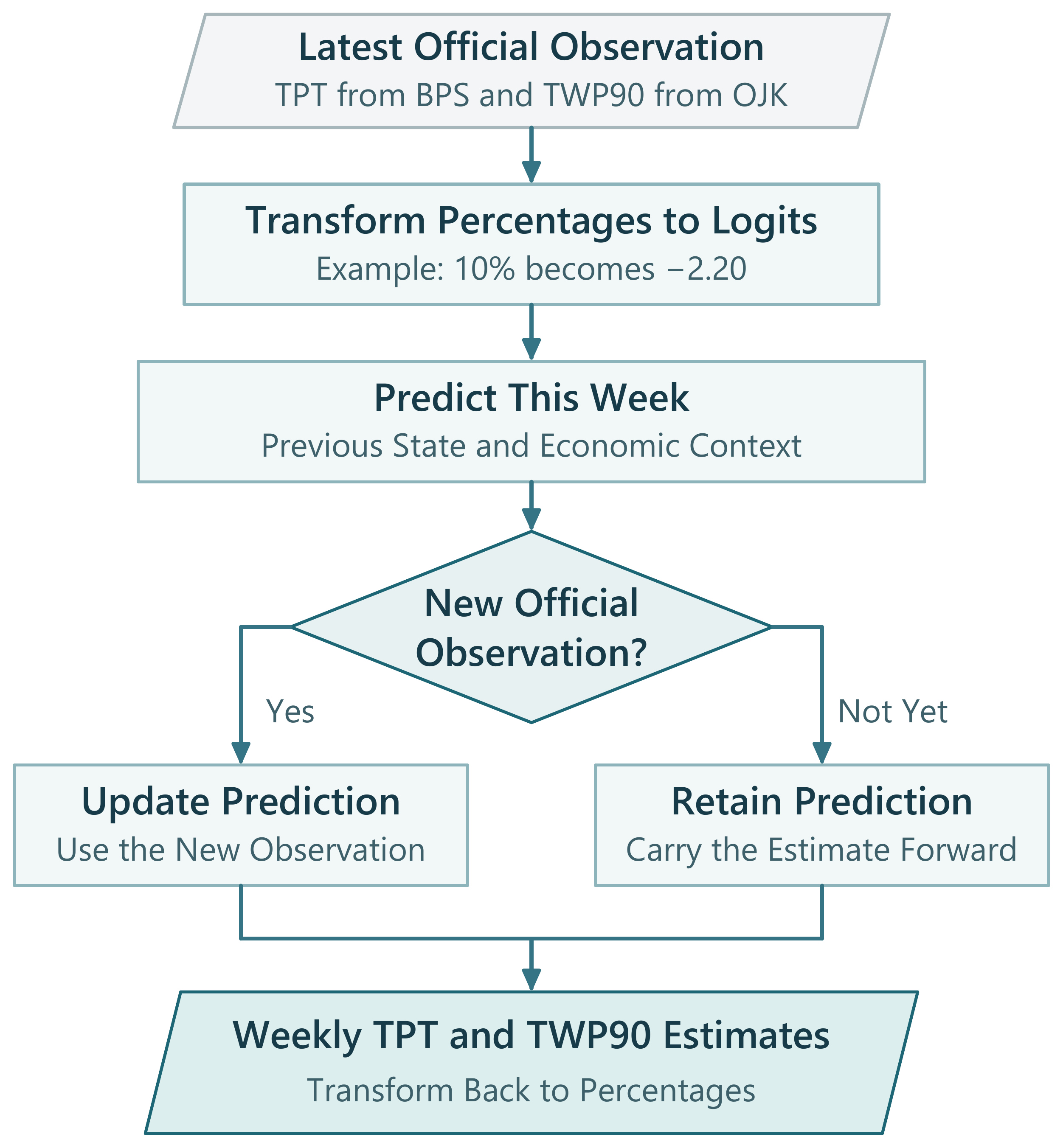}
\caption{From Official Observations to Weekly TPT and TWP90 Estimates. New observations are used to update predictions when available.}
\end{figure}

\subsection*{Kalman Prediction and Updating for TPT and TWP90}\label{kalman-prediction-and-updating-for-tpt-and-twp90}

Consider a province on a Sunday when no new financing report is available. The starting point is the latest estimate and its uncertainty. In the model, that estimate is summarised in \(m_{t-1}\), a vector containing common conditions and differences across provinces for TPT and TWP90. Here, \(t\) denotes an update time, such as the end of a week or reporting period. The matrix \(F_t\) carries the previous state forward to time \(t\). Available changes in the economic context are written as \(\Delta c_t\), while \(B\) contains the coefficients linking those changes to the estimated state. The minus sign on \(m_t^-\) denotes the estimate before a new observation is received. The prediction step in the Grievance specification is written as follows\nobreak\hspace{0.25em}\cite{short19}.

\[m_t^- = F_t m_{t-1} + B\,\Delta c_t.\]

If no new observation is available, the prediction and its uncertainty are carried forward to the next step. When an OJK report becomes available, the filter can compare two values for the same province and period. The first, \(z_t\), is the reported TWP90 transformed to the logit scale. The second, \(h_t(m_t^-)\), is the model's predicted value for the coverage of that report, also on the logit scale. Their difference indicates the direction and magnitude of the correction. The weight \(K_t\), known as the Kalman gain, determines how far this difference shifts the initial estimate towards the new observation. With \(m_t\) denoting the state after the correction, the update follows the Kalman formula\nobreak\hspace{0.25em}\cite{short26,short19}.

\[m_t = m_t^- + K_t\bigl[z_t-h_t(m_t^-)\bigr].\]

To understand this weight, consider a single province with one direct TWP90 observation. If \(V\) denotes the prediction-error variance and \(R\) the observation-error variance on the logit scale, the correction weight for this indicator is \(k=V/(V+R)\). The more precise the report is relative to the prediction, the closer the updated estimate is to the reported figure. In the full calculation, \(K_t\) is a matrix because several indicators and regions are estimated jointly. For a report covering several provinces, the model first combines the percentages using denominator weights, then transforms the result to the logit scale. The extended Kalman filter accounts for how small changes in the estimate for each province affect that combined value\nobreak\hspace{0.25em}\cite{short19}.

Return to the hypothetical province with a monthly TWP90 of 4\%. Suppose that before the report became available, the model had estimated TWP90 at 2\% for the same province and month-end. The estimate can now be updated using the 4\% calculated from the reported balances. On the logit scale, the 2\% prediction is approximately \(-3.892\) and the 4\% observation is approximately \(-3.178\). If their uncertainties are equal, \(k=0.5\) and the correction moves halfway across the difference on that scale. Denote the updated value by \(z^+\). The inverse logit transformation returns it to a percentage\nobreak\hspace{0.25em}\cite{short25}.

\[z^+ \approx -3.892 + 0.5\,[-3.178-(-3.892)] = -3.535,\qquad \frac{100}{1+\exp(-z^+)} \approx 2.83\%.\]

In this illustration, 4\% remains the recorded monthly observation. The updated estimate, approximately 2.83\%, becomes the model's starting point for the following week. If no further report is available, that week's value is again obtained through the prediction step. To see the same calculation for unemployment, return to province A in the earlier Sakernas example. Suppose that ahead of the survey round, the model predicts a TPT of 4\% for that period. When the survey results become available, 500 unemployed people in a labour force of 10,000 give an observation of 5\%. For this illustration with one direct observation, assume equal prediction and survey error variances, so that \(k=0.5\). On the logit scale, the 4\% prediction is approximately \(-3.178\) and the 5\% observation approximately \(-2.944\). Using the same notation for the update gives

\[z^+ \approx -3.178+0.5\,[-2.944-(-3.178)]=-3.061,\qquad \frac{100}{1+\exp(-z^+)}\approx 4.47\%.\]

The 5\% figure remains the recorded survey TPT. The updated estimate of approximately 4.47\% becomes the starting point for calculating the following week. Until a new observation arrives, the model carries that state forward using patterns across regions and changes in the economic context. The weight of 0.5 is chosen to illustrate the calculation. In the actual processing, the filter calculates the weight from prediction and observation uncertainty.

The date of the latest official observation accompanies each estimate. Four weekly figures between two monthly reports still rely on related information. When selecting an aggregation method for the index, the histories of estimates and observations at their original frequencies are therefore read separately. The start of the series also follows the model's readiness. Initial training uses data through 31 December 2024, a preceding state is constructed for 5 January 2025, and the first assessed week ends on 12 January 2025.

\section{Index Construction by GPT Astra}\label{index-construction-by-gpt-astra}

Once the five sources are aligned to the same week and region, up to 15 values are available for a province. Ten come from prices, two from news, and one each from police reports, TPT, and TWP90. Giving all fifteen values equal weight would give prices ten opportunities to influence the result. Averaging the five blocks still leaves a problem when two blocks convey some of the same information. Before deciding how to combine them, it is therefore necessary to examine how the variables have moved over time.

Consider crime news and police reports. Both counts may be high in a particular week because many outlets cover cases that are also reported to the police. In another week, one widely reported case may increase the article count while adding only one police report. The aggregation method depends on how often such patterns occur, how much history supports them, and whether recording and news coverage occur with a delay. A high correlation alone does not determine an appropriate weight.

\subsection*{Relationships among Variables}\label{relationships-among-variables}

Four methods are selected to examine a range of relationships, both linear and nonlinear. Pearson correlation measures linear relationships\nobreak\hspace{0.25em}\cite{short27}, while Spearman correlation captures the tendency of two variables to move together or in opposite directions based on their ranks\nobreak\hspace{0.25em}\cite{short28}. Mutual information (MI) and its normalised form, normalised mutual information (NMI), can capture more complex patterns, including relationships that change direction\nobreak\hspace{0.25em}\cite{short29,short30}. Granger causality testing adds a time dimension by asking whether the history of one variable helps predict another after accounting for the latter's own history\nobreak\hspace{0.25em}\cite{short31}. In the full design, 15 variables form 105 pairs. Variations in method, history length, and time lag produce up to 7,980 checks per province per week.

\subsection*{Program Selection by GPT Astra}\label{program-selection-by-gpt-astra}

An aggregation method suited to one province may not suit another. Even within the same region, prices and news coverage can change within a week while unemployment figures still come from the same survey. Comparisons of this kind must be repeated for 34 regions. GPT-6 Astra is used to examine these histories and develop aggregation programs from the data provided. Data sources, variable definitions, the calendar, and eligibility requirements are specified before Astra begins. Tang and colleagues use a related approach to construct signal formulas from stock prices and trading volumes, then test those formulas on historical market data\nobreak\hspace{0.25em}\cite{short32}.

Astra reads the history through the week preceding the target week. The evidence package contains summaries of each series, observation availability, and evidence of relationships appropriate to the method version in use. Astra then develops candidate aggregation programs and selects one supported by the evidence. A program may first summarise several prices or use historical scales to prevent large units from dominating. Programs may differ across provinces or weeks. If the evidence continues to support the same approach, that choice may also be retained.

\begin{figure}[H]
\centering
\includegraphics[width=160mm,keepaspectratio]{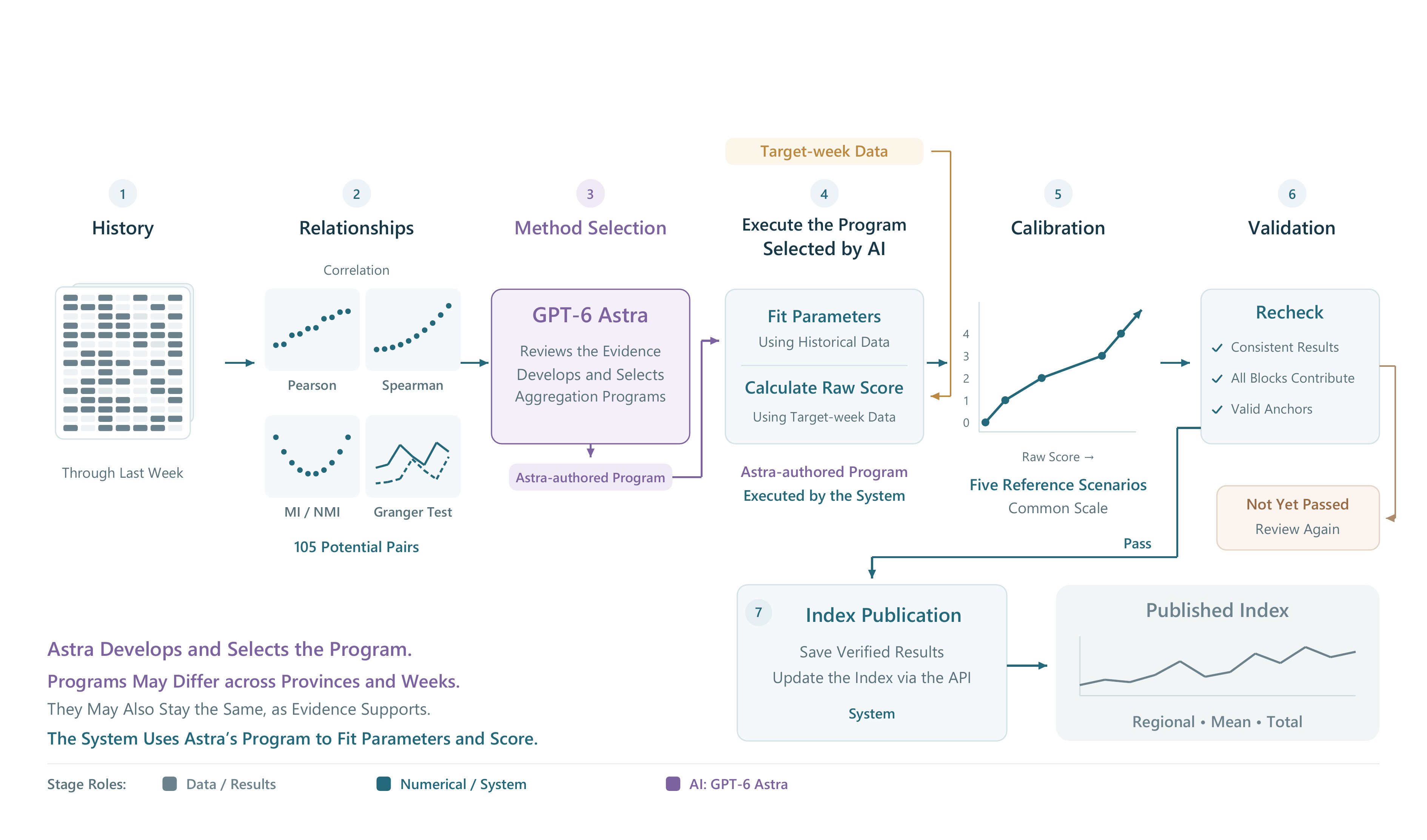}
\caption{Grievance Score Construction.}
\end{figure}

Various statistical techniques can combine the five data blocks into a Grievance index. Astra examines patterns and relationships among indicators to select an aggregation approach suited to each province and week, with the aim of mapping the pressures people face. The use of language models to assist this work has been studied in AgentAda by Abaskohi and colleagues. That system uses GPT-4o to select techniques from a supplied analytics library, then generates code from the documentation for the selected techniques\nobreak\hspace{0.25em}\cite{short33}. In Grievance, Astra's working environment is similarly defined by providing data, results from checks of relationships among variables, and processing requirements. These resources support its assessment of how regional indicators can be combined into a measure of societal pressure.

Decisions about indicator aggregation must then be expressed as calculations that can be executed and checked. At this stage, LLM-SR by Shojaee and colleagues provides an example of a language model proposing equation forms as programs. Equation parameters are then estimated through numerical optimisation, and evaluation results are used to improve subsequent proposals\nobreak\hspace{0.25em}\cite{short34}. Its connection to Grievance lies in using programs to express AI choices concretely: Astra proposes candidate rules for aggregating indicators, an executor runs and checks them, and the results are returned to Astra to select the candidate to use.

These studies illustrate the use of AI to select analytical techniques and construct computational programs. In Grievance, those capabilities determine how the supplied indicators are combined into an index of societal pressure for each province and week. The selected program is then executed to produce the weekly provincial Grievance index.

\section{Evaluation Against Social Protest Episodes}\label{evaluation-against-demonstration-episodes}

This evaluation uses the index series published through 1 November 2026. In the workflow that produced this series, AI received same-week Pearson correlations and a summary of the 20 strongest relationships. The figure of 7,980 in the methods section describes the scope of the expanded dependency-checking design. Results reconstructed using the complete design are not included in this backtest; comparison with protest dates does not resolve that audit.

The published series covers 95 weeks from 12 January 2025 across 34 regions, giving 3,230 possible scores, of which 3,211 are available. In the 19 missing cells, weekly price-change inputs from the PIHPS series were unavailable for all commodities, although non-price inputs remained available. There are 84 weeks with all 34 regions and 11 weeks with 31--33 regions. All weeks are retained so that the evaluation also reflects periods when some regions have less complete data.

\subsection*{National Mean and Total}\label{national-mean-and-total}

The national mean follows the definition of the arithmetic mean: the sum of the values divided by the number of observations\nobreak\hspace{0.25em}\cite{short35}. Here, an observation is a provincial score available in that week. The national total adds the same provincial scores. For week \(t\), the set of regions with valid scores is denoted by \(U_t\), and \(N_t\) is the number of its members. The symbol \(\sum\) adds the scores \(G_{u,t}\) of each region \(u\) in that set. Denoting the total by \(S_t\) and the mean by \(M_t\) gives the following relationship.

\[S_t=\sum_{u\in U_t}G_{u,t},\qquad M_t=\frac{S_t}{N_t}.\]

Each region receives equal weight in the mean. When coverage is constant across the target week and all reference weeks, the total differs from the mean only by a fixed multiplier, so the two series cross their relative thresholds at the same time. If coverage changes, for example from 32 to 34 regions, the total can rise even when individual regional scores change little. The two series are therefore tested separately, retaining the number of regions contributing to each value.

\subsection*{Signal Threshold and Timing}\label{signal-threshold-and-timing}

The first 13 weeks establish the reference history. In the following 82 test weeks, from 13 April 2025 to 1 November 2026, each score is compared with the 90th percentile (P90) of the preceding 13 calendar weeks in the same series. P90 marks the boundary of approximately the highest 10\% of scores in that reference history. A score exceeding it generates a signal because it is high relative to conditions in the preceding 13 weeks. The use of the 90th percentile as a threshold for elevated stress has a precedent in financial stress research, including Pietrzak (2021)\nobreak\hspace{0.25em}\cite{short36}. The 13-week reference window is a choice made for this study.

P90 is calculated using type 7 linear interpolation in the Hyndman and Fan classification\nobreak\hspace{0.25em}\cite{short37,short38}. With 13 reference values, it lies between the 11th and 12th values in ascending order. To preserve temporal ordering, each week's threshold is calculated only from earlier observations, following the principle also used in the time-series evaluation described by Hyndman and Athanasopoulos\nobreak\hspace{0.25em}\cite{short39}. Consecutive weeks above the threshold are treated as a single signal episode, beginning in the first week.

Testing temporal order requires an assumption about when a Sunday-labelled score becomes available. The protocol uses 06:00 Western Indonesian Time (WIB) on the following Tuesday, with events eligible for matching from the next calendar day. For each demonstration in chronological order, the closest unused signal onset within 1--28 days before the event is selected. Each signal and each protest event can be matched only once. Under this calendar, for example, the signal available on 6 May precedes the ride-hailing drivers' demonstration on 20 May 2025 by 14 days. Actual historical publication times may differ from this assumption: the score for 1 November 2026 was published on 9 November, whereas the simulation places its availability on 3 November.

\subsection*{Selection of Social Protest Episodes in Jakarta}\label{selection-of-demonstration-episodes-in-jakarta}

Jakarta provides a starting point for the evaluation because several social protests there can be traced from the demands voiced to their effects on residents' lives. In late August 2025, for example, damage to Transjakarta bus shelters disrupted journeys for passengers who had not joined the protests\nobreak\hspace{0.25em}\cite{short4}. Reports of demonstrations around the House of Representatives (DPR) and along the route towards the Hotel Indonesia roundabout (Bundaran HI) also document when participants began gathering and where events took place. These details allow event onset dates to be compared with the weeks in which the index generated signals.

Six episodes meet the requirements for evaluation. Table 2 presents each onset date and the number of participants reported at particular times and locations. Selection does not impose a minimum participant count, and other cities have not yet been searched in the same way. The scale of the Jakarta social protest therefore cannot yet be compared with that of demonstrations elsewhere. Each episode retains its first day as the onset date, even when participation or disruption increased several days later.

\subsection*{National Index Results}\label{national-index-results}

In the national mean series, 18 weeks exceed the threshold and form 12 signal episodes. In the total series, 19 weeks form 13 episodes. Each series generates a signal before three of the six eligible social protest events. This reading starts from the demonstration date and asks whether a signal preceded it. For someone following the index each week, the sequence is reversed: what happens in the 28 days after a signal appears? In the mean series, eight of the eleven episodes with a complete 28-day follow-up are unmatched to demonstrations in the catalogue; in the total series, nine of twelve are unmatched. Each series also has one episode for which a full 28-day follow-up is not yet possible. Unmatched episodes remain part of the interpretation of the index: the absence of a recorded demonstration within that window does not show that the pressure reflected in the score has disappeared.

\begin{figure}[H]
\centering
\includegraphics[width=160mm,keepaspectratio]{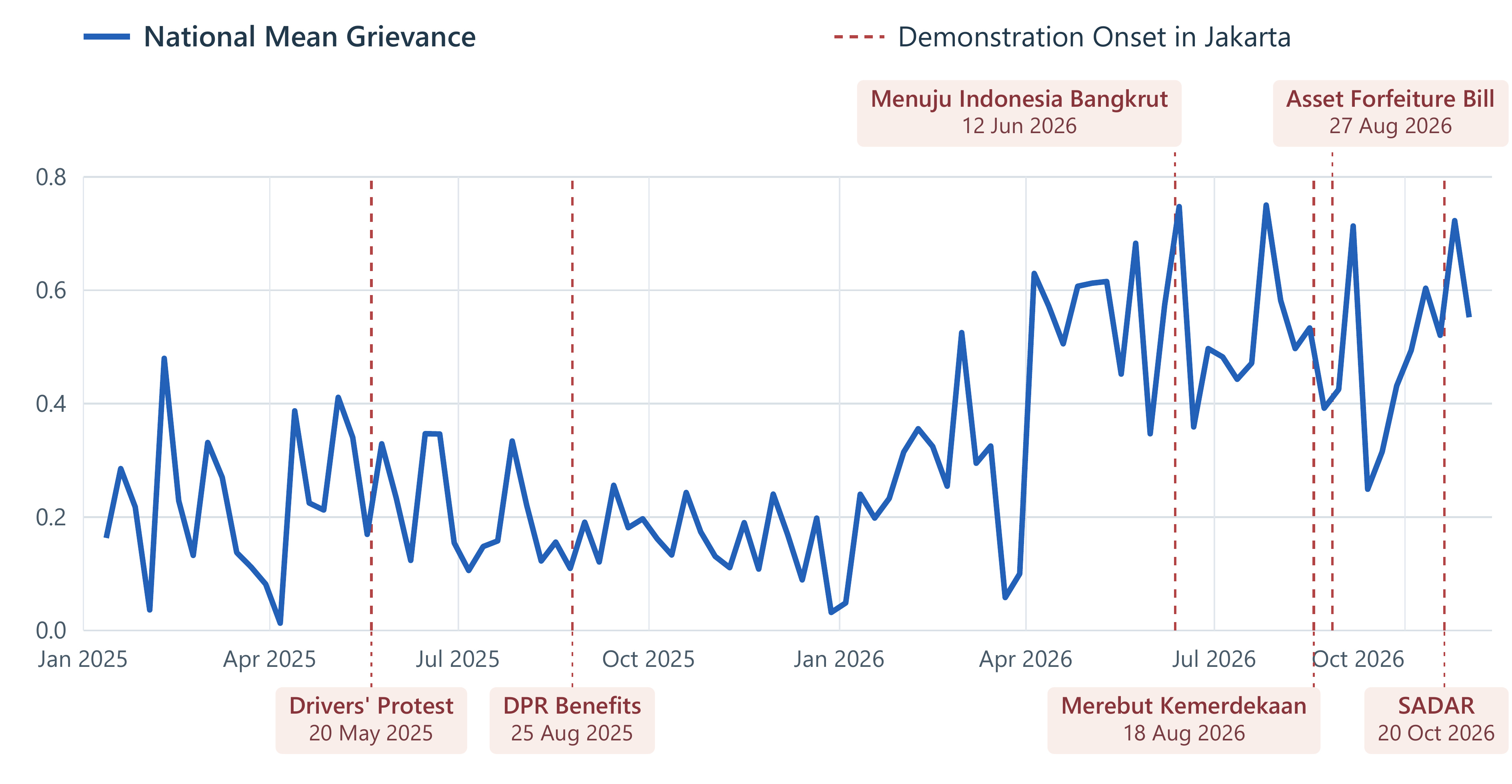}
\caption{National Mean Grievance Index and Social Protest Onsets in Jakarta. The blue line follows the mean of the provincial scores available each week. Red dashed lines mark the onsets of the six events of social protest evaluated in Table 2.}
\end{figure}

Figure 3 shows a sharp increase in the national mean in early September 2026. On 6 September, it reaches 0.7133, still slightly below that week's threshold of 0.7143. In the same week, the national total of 24.2519 exceeds its threshold of 23.6897. This difference arises because the target week covers 34 regions, whereas some reference weeks cover fewer. The additional signal episode in the total series is not followed by a catalogue demonstration within 28 days.

Table 2 identifies which protest events were preceded by signals by matching signal onsets to the first date of each event. A national signal precedes the ride-hailing drivers' demonstration. For the August 2025 protests against DPR members' benefits, which later escalated into unrest, neither national series generates a signal meeting the timing rule.

\begin{table}[H]\centering\small
\caption{Six Evaluated Social Protests and the Interval from Signal to Event Onset}
\begin{tabularx}{\linewidth}{@{}P{24mm}YP{19mm}P{18mm}@{}}
\toprule
Onset date & Episode and reported participants & National & DKI\\
\midrule
20 May 2025 & Ride-hailing drivers' demonstration. \href{https://katadata.co.id/berita/industri/682c37f518911/lebih-dari-1000-ojol-demo-di-kawasan-patung-kuda-jalan-merdeka-selatan-ditutup}{Katadata} reports more than 1,000 drivers gathering around Patung Kuda in the afternoon. & 14 days & 14 days \\[3pt]
25 Aug 2025 & Protests against DPR members' benefits. Around the DPR on 25 August, \href{https://www.investing.com/news/world-news/indonesian-police-clash-with-protesters-against-parliamentarians-salaries-4209114}{Reuters} reports hundreds of demonstrators, while the \href{https://apnews.com/article/49e31c7074aab8375aec06143f6b2edc}{Associated Press} report describes thousands. & - & - \\[3pt]
12 Jun 2026 & Menuju Indonesia Bangkrut. \href{https://jakarta.suara.com/read/2026/06/12/142045/gemakan-menuju-indonesia-bangkrut-mahasiswa-gelar-aksi-di-bundaran-hi}{Suara Jakarta} reports hundreds of students from FMN and BEM. \href{https://m.antaranews.com/amp/berita/5605909/sempat-bersitegang-massa-aksi-dan-aparat-duduk-bersama-saat-berorasi}{ANTARA} places the demonstration around Tosari, on the approach to HI. & 17 days & 17 days \\[3pt]
18 Aug 2026 & Merebut Kemerdekaan. \href{https://rmol.id/amp/2026/08/18/718746/ratusan-massa-aksi-bem-ui-belum-tembus-bundaran-hotel-indonesia}{RMOL} reports hundreds of participants in front of UOB, on the approach to HI. & 21 days & - \\[3pt]
27 Aug 2026 & Social Protest at the DPR concerning the Asset Forfeiture Bill in Senayan. \href{https://kabar24.bisnis.com/read/20260827/15/1999366/demo-27-agustus-massa-masih-bertahan-hingga-malam-di-depan-dpr}{Bisnis} covers the protest outside the DPR. The description accompanying \href{https://www.youtube.com/watch?v=Bd6FUSkAHwk}{Kompas TV Malang's} report mentions hundreds of participants in the morning. & - & - \\[3pt]
20 Oct 2026 & Demonstration organised by the SADAR committee (Selamatkan Daulat Rakyat). \href{https://www.suara.com/news/2026/10/20/191500/massa-aksi-tugu-tani-mulai-bubarkan-diri}{Suara} covers the protest at Tugu Tani on 20 October without giving a participant count. The \href{https://tirto.id/info-demo-28-oktober-di-jakarta-titik-aksi-dan-jalan-terdampak-hEjH}{call to demonstrate} on 28 October uses \#IndonesiaSadar. On that day, \href{https://tirto.id/ribuan-massa-aksi-masih-bertahan-di-bundaran-hi-hEl4}{Tirto} reports thousands of participants at HI. & - & 7 days \\[3pt]
\bottomrule\end{tabularx}\end{table}

The national and DKI columns show the interval, in days, from signal onset to social protest onset. A `-' indicates that index data are sufficiently complete for the check, but no signal onset meets the matching rule within 1--28 days before the event. It does not mean that the index is missing, the score is low, or societal pressure is absent. Where index data are too incomplete for this check, the result is labelled insufficient data. The social protests on 20 and 28 October are treated as a single wave beginning on 20 October.

Grievance is used to read societal pressure in much the same way as a temperature reading. A rising score directs attention to changes in its constituent indicators, such as growing overdue financing balances or police reports. Those changes warrant attention even without demonstrations. After examining the timing relative to events, the discussion therefore turns to the pressures reflected in the data for that week.

An example is DKI Jakarta in the week ending 12 October 2025. Estimated TWP90 reaches 3.62\%, which is 0.43 percentage points above the preceding 13-week median of 3.19\%. In the same week, 849 police reports are recorded, compared with a median of 738 over the preceding 13 weeks. The Grievance score of 0.621 also exceeds the signal threshold of 0.305. In the backtest simulation, this signal is assumed available on 14 October 2025. No demonstration onset appears in the study catalogue during the following 28 days, through 11 November 2025. Nevertheless, the week's data still show a higher overdue balance share and more police reports.

An estimated TWP90 of 3.62\% means that approximately Rp3.62 of every Rp100 of outstanding financing is more than 90 days overdue. The preceding 13-week median corresponds to Rp3.19 of every Rp100. The share of balances with overdue payments is therefore above its median for that period. The absence of a catalogue demonstration does not remove this payment difficulty. The higher number of police reports also provides a reason to examine security conditions, while distinguishing recorded reports from all crimes that occurred. These two indicators identify financing and security conditions that warrant attention, even without a recorded social protest onset during the observation window.

Pressure indicators do not always rise together. In that same week, estimated TPT of 6.05\% is slightly below the preceding 13-week median of 6.16\%. In this example, the higher overdue balance share and number of police reports are therefore not accompanied by unemployment above its recent median. This is the earliest DKI signal among those with a complete 28-day follow-up, no subsequent social protest onset, and TWP90 above the preceding 13-week median. The TWP90 and TPT figures are weekly estimates: TWP90 is derived from monthly data, whereas TPT comes from periodic surveys.

For the national index, the `-' for the event of social protest on 20 October 2026 also needs to be read alongside the score trajectory. The national mean moves from 0.315 on 20 September to 0.604 on 11 October, falls to 0.521 on 18 October, and rises to 0.723 on 25 October. Under the backtest rules, no signal onset can be matched to the protest event in the preceding 1--28 days. Yet changes in the score before and during the protest wave still provide a starting point for investigating societal pressure, by examining which indicators changed in those weeks.

The `-' therefore describes only the temporal matching between a signal and a demonstration. To understand societal pressure during the same period, the score must still be read alongside prices, unemployment, financing, reports, and news. Rising temperature need not immediately become fire; pressure reflected in these indicators can persist without a documented social protest event.

\subsection*{DKI Jakarta Index Results}\label{dki-jakarta-index-results}

The SADAR committee's protest wave illustrates why location matters to interpretation. In the simulation, the DKI signal is available on 13 October 2026, seven days before the demonstration begins at Tugu Tani. The national signal begins only on 27 October, after the wave is already under way. For Merebut Kemerdekaan, the sequence differs: the national signal is available on 28 July, three weeks before 18 August, while DKI has no matching signal. Two series can achieve the same number of matches while preceding different events.

\begin{figure}[H]
\centering
\includegraphics[width=160mm,keepaspectratio]{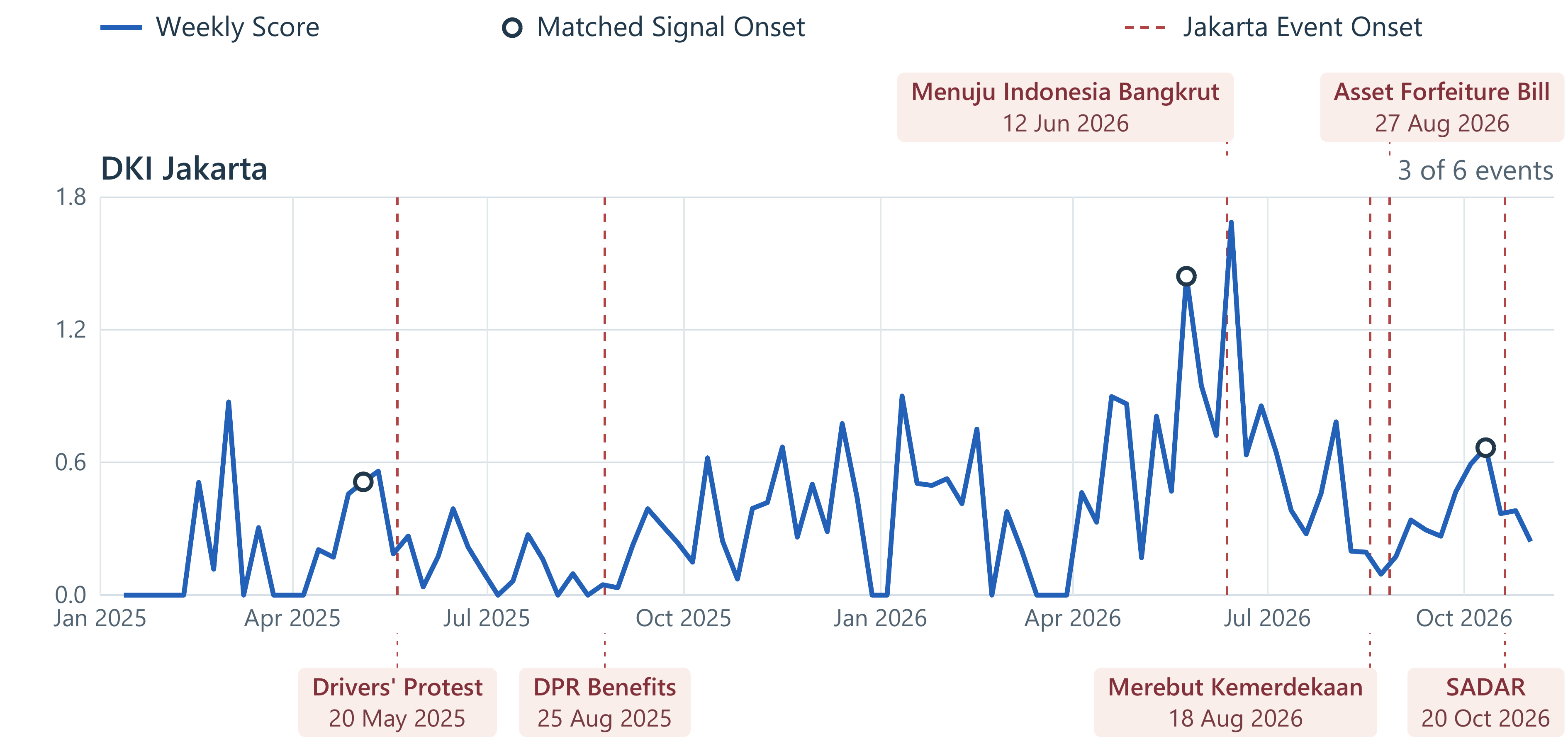}
\caption{Weekly Grievance Index for DKI Jakarta and Social Protest Onsets in Jakarta. Circles mark scores at the week endings when matched signal episodes begin. Red lines mark social protest onset dates in Jakarta.}
\end{figure}

In the week ending 11 October 2026, for example, DKI's score reaches 0.67, exceeding that week's threshold of 0.57. The circle on the curve marks this week. Under the evaluation calendar, the score becomes available on Tuesday, 13 October, giving a seven-day interval before the SADAR demonstration on 20 October.

\begin{table}[H]\centering\small
\caption{Social Protest Events Preceded by Signals and Signal Episodes with Follow-up}
\begin{tabularx}{\linewidth}{@{}YP{24mm}P{17mm}P{25mm}P{24mm}@{}}
\toprule
Series & Events preceded / eligible & Signal episodes & Unmatched in a full 28 days & Incomplete follow-up\\
\midrule
National mean & 3/6 & 12 & 8 & 1 \\[3pt]
National total & 3/6 & 13 & 9 & 1 \\[3pt]
DKI Jakarta & 3/6 & 10 & 7 & 0 \\[3pt]
North Sumatra & 4/6 & 14 & 9 & 1 \\[3pt]
DI Yogyakarta & 4/6 & 12 & 8 & 0 \\[3pt]
North Kalimantan & 4/6 & 14 & 10 & 0 \\[3pt]
South Sulawesi & 4/6 & 16 & 12 & 0 \\[3pt]
\bottomrule\end{tabularx}\end{table}

The unmatched column counts signal episodes with no subsequent catalogue social protest onset during a full 28-day observation window. These counts describe only the temporal relationship between signals and events. Understanding societal pressure in those weeks still requires examining the index inputs, as in the following DKI example.

The earliest of DKI's seven unmatched signal episodes with a complete 28-day follow-up is selected chronologically. In the week of 14 September 2025, DKI's score reaches 0.391, above the threshold of 0.264. Signal onset falls on 16 September under the evaluation calendar, with no catalogue social protest onset through 14 October. In that initial week, six of the ten commodities show price movements above their respective preceding 13-week medians. Police reports reach 738 (median 719), criminal news reaches 11 articles (median 9), and political news excluding the criminal overlap reaches 14 articles (median 7). Estimated TPT of 6.07\% and TWP90 of 3.02\% are instead below their respective medians of 6.16\% and 3.54\%. The observed pattern is one of price movements and increased reporting and news coverage. This comparison does not establish the size of each input's contribution to the score.

The same rules are applied to all 34 provincial series. A region needs a score in the evaluated week and in the preceding 13 calendar weeks. A missing score also leaves several subsequent windows without a complete reference history. Of the 204 combinations of provinces and six events of social protest, 191 are eligible for evaluation. West Kalimantan, for example, has only one protest event with an eligible window. Table 3 presents DKI because its location corresponds to the catalogue, followed by the four provinces achieving four matches. No series achieves five. All provincial series are compared against the Jakarta demonstration calendar, so results outside DKI describe temporal correspondence across regions.

\begin{figure}[H]
\centering
\includegraphics[width=160mm,keepaspectratio]{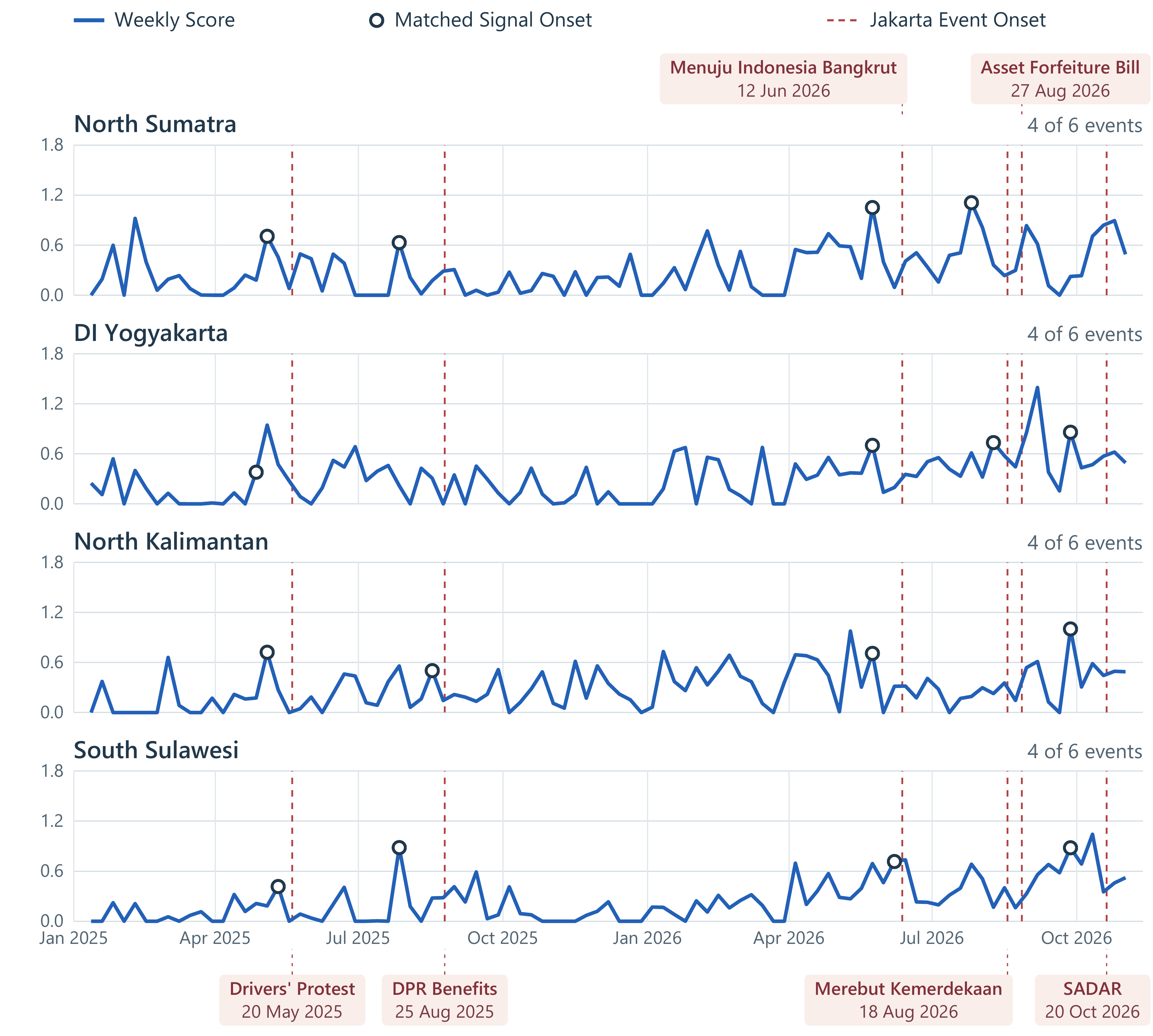}
\caption{Weekly Grievance Indices for the Four Provinces with the Most Social Protest Matches. All four panels use the same scale. Circles and red lines follow the markers used in the DKI Jakarta chart.}
\end{figure}

The four curves show why match counts alone do not tell the whole story. Signals in all four provinces precede the May 2025 ride-hailing drivers' demonstration and the social protest on 12 June 2026. For the protests against DPR benefits on 25 August 2025, only North Sumatra, North Kalimantan, and South Sulawesi among these four have preceding signals. All event dates in the charts refer to demonstrations in Jakarta.

The geographical extent of this correspondence also varies by event. A signal precedes the ride-hailing drivers' demonstration in 20 of the 32 eligible regions. For the Jakarta social protest on 27 August 2026, score histories are sufficiently complete to check 30 of the 34 provinces. In East Java and Maluku, signals first appear on 18 August under the simulation calendar, nine days before the demonstration. In the other 28 provinces with adequate data, no signal onset meets the matching rule for that event. The remaining four provinces lack sufficient data. Selecting provinces from the 34 series after seeing which dates match would give an overly optimistic impression. An evaluation focused on a particular region needs to specify the monitored series in advance and assemble an event catalogue for that region.

\section{Discussion}\label{discussion}

The matching tables show the timing of signals relative to recorded social protest events. To understand the pressures Grievance aims to map, those results need to be read alongside indicator conditions in the same week, including weeks without matched events. Judged by match counts alone, Jakarta's result appears identical to the national result: both generate signals before three demonstrations. The difference emerges when the events are examined individually. Ahead of the SADAR committee's demonstration, a signal appears first in DKI. Ahead of Merebut Kemerdekaan, the preceding signal instead appears in the national index. Reading the two series together helps identify changes in Jakarta that may be missed by the national mean.

Comparison with other provinces shows why a signal also needs to be interpreted in its local context. For the demonstration on 27 August, increases meeting the rule are found in East Java and Maluku. Those series are being compared with a demonstration date in Jakarta. Establishing whether residents in those two provinces faced similar pressures requires examining what changed in local prices, employment, financing, or security in the same week.

Political news may include announcements and preparations for demonstrations. If a score moves before the demonstration date, the content of that week's news therefore needs to be examined: media attention may already have increased because protest plans had become public. Coverage also affects which demonstrations enter the catalogue. A study in Washington, D.C., finds that large demonstrations and topical issues are more likely to receive coverage\nobreak\hspace{0.25em}\cite{short40}. For Jakarta, this leaves several possibilities when a signal is not followed by a catalogue demonstration. Pressure may persist without open protest, other demonstrations may go unrecorded, or regional indicators may inadequately represent residents' experiences that week. The catalogue alone cannot distinguish these possibilities.

The DKI example on 12 October 2025 shows an estimated share of outstanding financing more than 90 days overdue above its recent historical median, even though the index signal is unmatched to a demonstration. The absence of a catalogue event does not remove this payment difficulty. It can be examined alongside unemployment, police reports, and criminal news in the same week to understand employment and security conditions in the region. When several indicators deteriorate together, evidence from multiple sources supports further examination of ongoing pressure. This reading does not require every indicator to rise or assume that such changes will inevitably lead to demonstrations. Pressure can persist for weeks without becoming open protest. If Grievance remains high for several weeks, the threshold calculated from its history can rise too: pressure remains visible in the score even when no new signal appears.

When Grievance is high, the first question is what is changing in that region. Demonstration dates then help assess whether those changes occur close to documented protests. Understanding why residents eventually take to the streets also requires examining the triggering events and the grievances they had already experienced.

\section{Concluding Remarks and Further Works}\label{conclusions-and-recommendations}

Grievance brings together five sources to follow the pressures people face from week to week. Provincial scores provide a starting point for investigating when and where changes occur, while the mean and total summarise those changes nationally. Across 95 observation weeks, each national series generates signals before three of the six eligible Jakarta demonstrations. With a complete 28-day follow-up, eight episodes in the mean series and nine in the total series remain unmatched to catalogue events. An increase in the index is therefore best read as a reason to examine local conditions. A high score or a sharp rise is insufficient to establish that a demonstration or riot will occur.

GPT-6 Astra examines historical data and evidence of relationships among indicators for each province and week. Astra constructs and selects a program for combining them. An executor fits parameters to historical data, runs the program, and checks the score against common stress scenarios. This division of work allows patterns that differ across regions to be considered within a shared measurement framework. Further investigation of the concept of grievance, incorporating the analysis of additional unstructured data sources, could be undertaken in future research to refine the index and assess its sensitivity over time. The depth and breadth of data analysis could also be expanded by leveraging the continuously evolving capabilities of artificial intelligence (AI), which offer increasing opportunities for methodological advancement.

The publication date of each score needs to be recorded so that future evaluations can follow the information available from week to week. Ultimately, a single national figure summarises changes that can differ across provinces. Population weighting therefore merits testing alongside the current mean. The present mean gives each province with an available score equal influence, whereas population weighting gives greater influence to changes in more populous regions. Weights from BPS data can be fixed before evaluation, and the weighted series can then be compared with the simple mean and total over new periods using the same signal rules. These ways of reading the national figure return attention to Grievance's original purpose: following where pressure begins to rise and how it changes from week to week.

\end{document}